%% file: qcd_modes_letter_prl.tex
\documentclass[aps,prl,twocolumn,superscriptaddress,reprint]{revtex4-1}
\newif\ifsupplementseparate
\supplementseparatefalse

\input{prl_macros.tex}

\ifsupplementseparate
\fi

\begin{document}

\title{Hydrodynamics for weakly coupled non-abelian gauge theories -- Spectrum of the collision operator, dispersion relation \& non-hydrodynamic modes}

\author{S\"oren Schlichting}
\author{Ismail Soudi}
\affiliation{Fakult\"at f\"ur Physik, Universit\"at Bielefeld, D-33615 Bielefeld, Germany}

\begin{abstract}
We investigate the spectrum of hydrodynamic and non-hydrodynamic excitations in leading-order effective kinetic theory of pure glue QCD. We demonstrate that, unlike in scalar $\phi^4$ theory, the linearized collision operator exhibits a spectral gap, with isolated modes below the continuum spectrum. We find that the lowest isolated shear mode dominates the shear viscosity and relaxation time, so that second-order hydrodynamics is effectively controlled by a single relaxation rate. We further obtain the dispersion relation of sound modes as well as the first non-hydrodynamic excitations in the sound channel, for which the spectral gap of the linearized collision operator guarantees a finite radius of convergence of the gradient expansion.
\end{abstract}

\maketitle

\paragraph{Introduction.}%
Viscous relativistic hydrodynamics provides an excellent phenomenological description of the space-time dynamics of the quark-gluon plasma (QGP) produced in high-energy heavy-ion collisions at the Relativistic Heavy-Ion Collider (RHIC) and the Large Hadron Collider (LHC)~\cite{Heinz:2013th,Gale:2013da,Romatschke:2017ejr}. Since hydrodynamics provides an effective theory of the long-time, long-wavelength excitations, its unreasonable effectiveness in describing the dynamics of such small and short lived systems has triggered numerous investigations into its systematic derivations from QFT~\cite{Baier:2007ix}, the emergence of hydrodynamic behavior from the underlying microscopic dynamics~\cite{Schlichting:2019abc,Kurkela:2015qoa,Kurkela:2018wud,Du:2020dvp,Kamata:2020mka,Berges:2013fga,Du:2023bwi}, the range of applicability of fluid dynamics~\cite{Romatschke:2015gic,Kurkela:2017xis,Ambrus:2022qya,Ambrus:2021fej} as well as the structural properties of the theory~\cite{Heller:2013fn,Grozdanov:2019kge,Gavassino:2024pgl}.

Near global equilibrium, hydrodynamics is applicable whenever long lived hydrodynamic excitations, such as sound modes or shear waves, dominate over shorter lived non-hydrodynamic excitations of the system~\cite{Kovtun:2012rj,Romatschke:2017ejr}. Hence, to understand the applicability of hydrodynamics for a specific system, it is imperative to understand not only its equilibrium and transport properties as encoded in the equation of state and transport coefficients, but also the spectrum of non-hydrodynamic excitations of the theory. Stable and causal formulations of relativistic hydrodynamics, such as MIS~\cite{Muller:1967zza,Israel:1979wp}, rBRSSS~\cite{Baier:2007ix}, DNMR~\cite{Denicol:2012cn} or BDNK~\cite{Bemfica:2017wps,Kovtun:2019hdm,Bemfica:2020zjp} all include such non-hydrodynamic modes in a very particular form, where non-hydrodynamic modes describe transient excitations that decay exponentially in time at a specific rate, as described by simple poles of retarded correlation functions $G^{R}_{ee}(\omega,k)$ of the energy-momentum tensor in complex frequency space~\cite{Kovtun:2012rj,Romatschke:2015gic}. However, microscopic theories can exhibit much more complicated transient dynamics, as is well established for strongly coupled $\mathcal{N}=4$ SYM theory using holographic methods~\cite{Kovtun:2005ev,Heller:2013fn}, where even for spatially homogeneous excitations ($k=0$) the spectrum of non-hydrodynamic modes features a sequence of poles in the complex frequency plane related to the quasi-normal modes of holographic black holes. Similarly,  non-hydrodynamic excitations have also been investigated in effective kinetic theories~\cite{Kurkela:2017xis}, specifically in the relaxation time approximation~\cite{Romatschke:2015gic,Heller:2016rtz,Kurkela:2017xis}, as well as for scalar fields ($\phi^4$)~\cite{Moore:2018mma,Denicol:2022bsq,Ochsenfeld:2023wxz}. While for the relaxation-time approximation non-hydrodynamic modes form a branch cut ~\cite{Romatschke:2015gic,Kurkela:2017xis,Bajec:2024jez,Brants:2024wrx,Hu:2024tnn} at fixed relaxation rate $(\omega)$, the spectrum of non-hydrodynamic modes for scalar $\phi^4$ theory is gapless and extends all the way to $\text{Im}(\omega)=0^{+}$~\cite{Moore:2018mma,Ochsenfeld:2023wxz,Gavassino:2024rck}, associated with the fact that in scalar field theory transient excitations can be realized by arbitrarily long lived high-energy particles~\cite{Gavassino:2024rck}.

For QCD the transport coefficients have been computed in an effective kinetic theory at leading~\cite{Arnold:2003zc,York:2008rr} and next-to-leading order~\cite{Ghiglieri:2018dib,Ghiglieri:2018dgf}, however, the spectrum of non-hydrodynamic excitations has not been investigated systematically to date.
In this letter, we show that -- in sharp contrast to scalar $\phi^4$ theory -- the spectrum of the collision operator of leading order effective kinetic theory of pure glue QCD exhibits a gap, and features a discrete spectrum of low-lying eigenvalues, which give rise to isolated non-hydrodynamic modes.
By analyzing the kinetic response to spatially inhomogeneous perturbations ($k \neq 0$), we demonstrate that these isolated modes provide the dominant contribution to the transport coefficients $\eta$ and $\tau_{\pi}$, and determine the structure of non-hydrodynamic excitations of the theory.

\paragraph{Spectrum of the linearized collision operator.}%
The starting point of our analysis is the effective kinetic theory of QCD~\cite{Arnold:2002zm}, which describes the dynamics of the phase-space distribution $f(x,p)$ of quasi-particles in terms of the relativistic Boltzmann equation $p^{\mu}\partial_{\mu} f(x,p)= C[f](x,p)$, where at leading order in the gauge coupling $g_s$ the collision integral features elastic $2\leftrightarrow 2$ interactions with self-consistently screened matrix elements~\cite{Arnold:2002zm,Arnold:2003zc} and effective $1 \leftrightarrow 2$ inelastic interactions, which describe the emission and absorption of non-Abelian Bremsstrahlung~\cite{Arnold:2002ja,Arnold:2002zm}.
We restrict ourselves to pure glue QCD $(N_f=0)$ with $g=2.4$ (if not stated otherwise) and expand around thermal equilibrium, $f=f_{\rm eq}+\delta f$ with $\delta f(x,p)=\int \frac{d^3k}{(2\pi)^3} f_{\rm eq}(1+f_{\rm eq})\chi_{k}(\vec{p})e^{ikx}$, such that the perturbations $\chi_{k}(p)$ at fixed wave vector $k$ satisfy the linearized Boltzmann equation
\begin{align}
    \partial_t\chi_{k}(\vec{p})=-( \mathcal{L}+i\hat{K})\chi_{k}(\vec{p})\;,
    \label{eq:evolution}
\end{align}
where $\hat{K}=\vec k\cdot \vec{p}/|\vec{p}|$. Defining the inner product $\langle \phi|\chi\rangle=\nu_g\int\frac{d^3p}{(2\pi)^3}f_{\rm eq}(1+f_{\rm eq})\phi\chi$, the linearized collision operator $\mathcal{L}$ becomes a symmetric  operator~\cite{Arnold:2003zc}, which, due to rotational invariance, is block-diagonal in a basis of spherical harmonics $\chi_{\ell,n}^{(m)}(\vec{p})=\chi_{\ell,n}(p)~\Ybar_{\ell}^{m}(\theta,\varphi)$\footnote{We normalize the spherical harmonics to the full solid angle, $\int d\Omega\,|\Ybar_{\ell}^{m}|^2=4\pi$, i.e.\ $\Ybar_{\ell}^{m}=\sqrt{4\pi}\,Y_{\ell}^{m}$ with the standard $Y_{\ell}^{m}$, such that $\Ybar_0^0=1$ and $\Ybar_\ell^0=\sqrt{2\ell+1}\,P_\ell(\cos\theta)$. A function $p\,\Ybar_\ell^m$ then has the norm $\langle p|p\rangle$ for every $\ell$, and the recurrence relation for $\cos\theta$ is unchanged.} and we will restrict ourselves to the azimuthally symmetric $m=0$ sector in the following.
Zero modes of the linearized collision operator correspond to the densities of the conserved quantities of the system, namely
the energy $\ezero \equiv \chi_{0,0}^{(0)}(\vec{p}) = p \Ybar_{0}^{0}(\theta,\varphi) /\sqrt{\langle p|p\rangle}$ and momentum $\eone \equiv \chi_{1,0}^{(0)}= p \Ybar_{1}^{0} (\theta,\varphi) /\sqrt{\langle p|p\rangle}$ in the case of pure glue QCD.  By considering the contribution of the perturbations to the entropy density $s=\nu_g\int\frac{d^3p}{(2\pi)^3}[(1+f)\ln(1+f)-f\ln f]$, one obtains $\delta s= T^{-1}\langle p | \chi \rangle -\frac{1}{2} \langle \chi | \chi \rangle$, such that by virtue of the $H$-theorem it follows that $dS/dt=- \partial_{t}\frac{1}{2} \langle \chi | \chi \rangle = \langle \chi | \mathcal{L} \chi \rangle \geq 0$, demonstrating that the spectrum of $\mathcal{L}$ is positive semi-definite.

Based on these properties, the spectral representation of the linearized collision operator takes the following form
\begin{align}
    \mathcal{L} = \sum_{\ell,m} \SumInt_{n}~\Omega_{\ell,n}~| \chi_{\ell,n}^{(m)} \rangle \langle \chi_{\ell,n}^{(m)} |
    \label{eq:Lspectral}
\end{align}
where the eigenfunctions for discrete and continuous modes are normalized as $\langle \chi_{\ell,n}^{(m)}|\chi_{\ell',n'}^{(m')}\rangle=\delta_{\ell\ell'}\delta_{mm'}\delta_{nn'}$, $\langle \chi_{\ell,\Omega}^{(m)}|\chi_{\ell',\Omega'}^{(m')}\rangle=\delta_{\ell\ell'}\delta_{mm'}\delta(\Omega-\Omega')$ and 
$\SumInt_{n} =\sum_{n}  + \int_{\Omega_{c}^{(\ell)}}^{\infty} d\Omega$,
sums over the discrete part of the spectrum and integrates over the continuum above the threshold $\Omega_c^{(\ell)}$.
While for $\Omega_c^{(\ell)}=0$ the spectrum is gapless,  the spectrum is gapped iff $\Omega_c^{(\ell)}>0$~\cite{Moore:2018mma}, and only discrete eigenvalues can populate the spectrum between the zero modes $\Omega_{0,0}=\Omega_{1,0}=0$ and the continuum.

\paragraph{Spectral gap \& high-energy criterion.}%
Now in order to develop a physical intuition for the spectrum, it proves insightful to consider the time evolution of a homogeneous $(k=0)$ perturbation $\chi_{\ell}^{(0)}(t)$, which follows as 
\begin{align}
    \chi_\ell(t)=\SumInt_n\langle \chi_{\ell,n}|\chi_\ell(0)\rangle\,\chi_{\ell,n}\,e^{-\Omega_{\ell,n}t}\;,
    \label{eq:chit}
\end{align}
such that isolated modes relax exponentially with a relaxation time $\sim 1/\Omega_{\ell,n}$, while the continuum yields a superposition of exponential relaxations, on time scales $\lesssim 1/\Omega_{c}^{(\ell)}$ which diverge for a gapless spectrum. Since intuitively any perturbation that features a compact support in momentum $p$ relaxes on a finite time scale, divergent relaxation times can only emerge from excitations with high momenta $p \gg T$. Hence, the location of the threshold $\Omega_{c}^{(\ell)}$ of the continuum is determined by the high-energy behavior of the interaction~\cite{Gavassino:2024rck}. Specifically, it was proven in ~\cite{Gavassino:2024rck} that if the interaction strength decreases sufficiently fast as a function of momentum, the spectrum is gapless. While this is the case for scalar $\phi^4$ theory, we will now demonstrate that this high-energy criterion is violated for QCD, which instead features a discrete spectrum of low-lying eigenvalues.

\begin{figure}[t]
    \centering
    \includegraphics{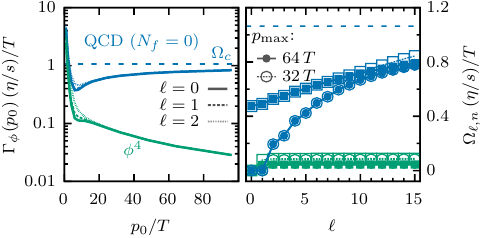}
    \caption{(left) Energy $(p_0)$ dependence of the relaxation rate~\eqref{eq:relaxrate} of the perturbation~\eqref{eq:trialgauss} in QCD ($N_f=0$) (blue) and $\phi^4$ theory (green), for $\ell=0,1,2$.
        (right) Smallest eigenvalues $\Omega_{\ell,n}$ of the linearized collision operator $\mathcal L$ for each $\ell$, with $p_{\max}=64\,T$ (filled) and $32\,T$ (open) (including the zero modes at $\ell=0,1$). Dashed horizontal lines show the continuum threshold $\Omega_c$ for pure glue QCD.}
    \label{fig:trial}
\end{figure}
We first consider a sequence of homogeneous ($k=0$) perturbations $|\phi_{p_0}\rangle$, which represent a distribution of hard partons with a typical energy $p_0$ and angular momentum $\ell=0,1,2$,
\begin{align}
    \phi_{p_0}(\vec p)=\frac{\exp\!\left[-8(p-p_0)^2/p_0^2\right]}{p\sqrt{f_{\rm eq}(p)(1+f_{\rm eq}(p))}}\,\Ybar_\ell^0(\theta,\varphi)\;,
    \label{eq:trialgauss}
\end{align}
\footnote{Note that for $\ell=0$ and $\ell=1$, the perturbations overlap with the zero modes of energy and momentum, and we do not project out the overlap.},
and investigate the relaxation rate 
\begin{align}
    \Gamma_{\phi}(p_0)=\frac{\langle\phi|\mathcal L|\phi\rangle}{\langle\phi|\phi\rangle}
    =\frac{\SumInt_n\Omega_{\ell,n}\,\langle\chi_{\ell,n}|\phi\rangle^2}{\SumInt_n\langle\chi_{\ell,n}|\phi\rangle^2}\;.
    \label{eq:relaxrate}
\end{align}
which by means of the spectral representation in Eq.~\eqref{eq:Lspectral}, can be expressed as an average over the spectrum weighted by the spectral overlap. Numerical results for $\Gamma_{\phi}(p_0)$ in kinetic theory for pure glue QCD and scalar $\phi^4$ theory are presented in Fig.~\ref{fig:trial}, where in order to enable a comparison, we have normalized $\Gamma_{\phi}(p_0)/T$ by the ratio of shear viscosity to entropy density $\eta/s$ of the respective theory (see below). While $\Gamma_{\phi}(p_0)$ is strictly $>0$ for any finite $p_0$, in scalar $\phi^4$ theory it decays as $\sim 1/p_0$ for $p_0\gg T$, and approaches zero in the limit $p_0 \to \infty$, such that perturbations carried by ever harder partons relax arbitrarily slowly and the spectrum is gapless~\cite{Gavassino:2024rck}. Conversely, for pure glue QCD the relaxation rate $\lim_{p_0\to\infty}\Gamma_{\phi}(p_0)$ converges to a finite value $\Omega_c^{(\ell)}$, which provides the rate at which hard partons relax irrespective of their energy, and the perturbations supported by these high-energy partons form a continuum starting precisely at $\Omega_c^{(\ell)}$.
We attribute this behavior to the fact that a hard parton in QCD exchanges energy $\sim T$ with the medium at a rate $\sim 1/g^4T$ that is independent of its energy~\cite{Arnold:2008vd}; indeed when modeled in the small-angle approximation as a Fokker-Planck equation for momentum diffusion~\cite{Blaizot:2014jna,Schlichting:2020lef}, the spectrum likewise has a finite threshold with isolated modes below it~\cite{Gavassino:2026zsz}.

We can also calculate the spectrum of the linearized collision operator directly following~\cite{Ochsenfeld:2023wxz}, by discretizing perturbations on a momentum grid with finite spacing $\Delta p$ up to a maximal momentum $p_{\rm max}$ (see Supplemental Material, Sec.~\ref{sec:supp1}), and we show the smallest two eigenvalues for each $\ell$ in the right panel of Fig.~\ref{fig:trial}.
While for scalar $\phi^4$ theory, the lowest eigenvalues decrease and approach $0^{+}$ as we increase $p_{\rm max}$, the results for pure glue QCD are rather insensitive to the discretization and converge towards the discrete eigenvalues $\Omega_{1/2}^{(\ell)}$.

\begin{figure}[th]
    \centering
    \includegraphics{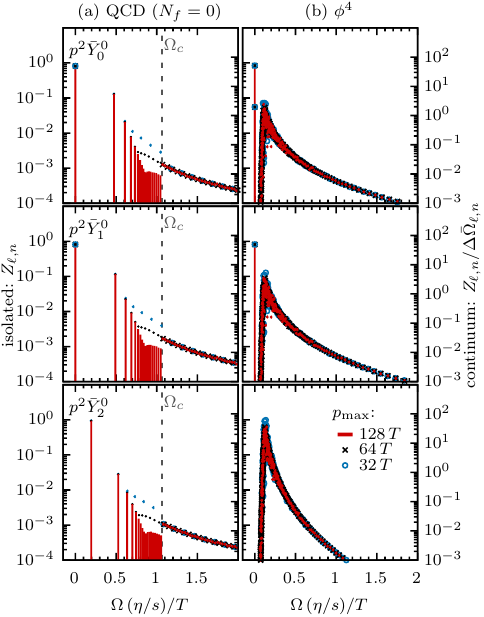}
    \caption{ Spectrum of the linearized collision operator of pure glue QCD (left) and scalar $\phi^{4}$ theory (right) for $\ell=0,1,2$ (top to bottom), represented by the spectral overlap $Z_{\ell,n} $ with a perturbation $O=p^2\Ybar_\ell^0$. Discrete contributions for $\Omega < \Omega_{c}^{(\ell)}$ are represented by $Z_{\ell,n} $ (left axis), while continuous contributions for $\Omega > \Omega_{c}^{(\ell)}$ are represented by the spectral density $Z_{\ell,n}(\Omega_{\ell,n})/\Delta\bar\Omega_{\ell,n}$. Different curves show the convergence of the residues/spectral density for $p_{\max}=128\,T$ (bars), $64\,T$ (crosses) and $32\,T$ (circles).}
    \label{fig:p2weights}
\end{figure}

Since any finite dimensional discretization is inevitably represented by discrete levels, we follow~\cite{Ochsenfeld:2023wxz} and distinguish isolated modes from the continuum by considering the overlap $Z_{\ell,n}=\frac{|\langle\chi_{\ell,n}|O_{\ell}\rangle|^2}{\langle O_{\ell}|O_{\ell}\rangle}$ of the eigenfunctions $|\chi_{\ell,n} \rangle$ with a representative perturbation $O_{\ell}(\vec{p})=p^2 \Ybar_{\ell}^{0}(\theta,\varphi)$.
Now as $p_{\max}\to\infty$ at fixed $\Delta p$, an isolated mode keeps its level $\Omega_{\ell,n}$ and residue $Z_{\ell,n}$, while the levels of the continuum become denser, each carrying $Z_{\ell,n}\simeq Z_\ell(\Omega_{\ell,n})\,\Delta\Omega_{\ell,n}$ with a spacing $\Delta\Omega_{\ell,n}\to0$.
By comparing results for different $p_{\max}=32\,T$, $64\,T$ and $128\,T$, as shown in Fig.~\ref{fig:p2weights} for $\ell=0,1,2$ (top to bottom) in pure glue QCD (left panel) and scalar $\phi^4$ theory (right panel), we can therefore distinguish discrete and continuous components of the spectrum.

We find that for pure glue QCD, the eigenfunctions of the low-lying modes are localized at momenta $\sim T$ and decay well before the cutoff (Supplemental Material, Fig.~\ref{fig:eigfun}), such that their eigenvalues $\Omega_{\ell,n}$ and residues $Z_{\ell,n}$ are identical at all three cutoffs $p_{\rm max}$ and they carry most of the spectral weight of the perturbation. Conversely, the eigenfunctions of the modes with $\Omega>\Omega_c^{(\ell)}$ extend up to $p_{\max}$; these levels form the continuum as the residue of each level halves when the cutoff is doubled while their spectral weight $\rho(\Omega_{\ell,n}) \simeq Z_{\ell,n}(\Omega_{\ell,n})/\Delta\Omega_{\ell,n}$ shown in Fig.~\ref{fig:p2weights} stays fixed. We note that just below $\Omega_c$ the residues also shrink with the cutoff due to isolated modes that accumulate near the threshold. Similar to the hydrogen-like spectrum of Fokker-Planck kinetic theory~\cite{Gavassino:2026zsz}, the isolated modes in the vicinity of $\Omega_{c}$ extend to higher and higher momenta, so that any finite cutoff only resolves the few lowest ones.

Conversely in scalar $\phi^4$ theory there is no spectral gap, and the contribution of all levels collapses onto a cutoff-independent spectral density. Since the small $\Omega$ part of the spectrum is supported by hard particles, whose overlap with $O_{\ell}$ is exponentially suppressed, the spectral density falls off exponentially at small $\Omega$; nevertheless the spectrum itself is gapless.

\paragraph{Hydrodynamic \& non-hydrodynamic excitations at finite $k$.}---%
Next, to demonstrate the consequences of the discrete spectrum, we investigate the dynamics of linearized perturbations at finite $k\neq0$ as in~\cite{Gavassino:2026zsz}. We first note that by virtue of the recurrence relation  for spherical harmonics  $\cos\theta\, \Ybar_\ell^0(\theta,\varphi) = \frac{\ell + 1}{\sqrt{(2\ell + 1)(2\ell + 3)}}\, \Ybar_{\ell+1}^0(\theta,\varphi) + \frac{\ell}{\sqrt{(2\ell - 1)(2\ell + 1)}}\, \Ybar_{\ell-1}^0(\theta,\varphi)$
the self-adjoint operator $\hat{K}=k \cos(\theta)$ couples energy $\ezero{}$ and momentum $\eone{}$ according to
\begin{align}
\langle \ezero | \hat{K} | \eone \rangle = k/\sqrt{3}\;, \qquad \langle \eone | \hat{K} | \ezero \rangle = k/\sqrt{3}\;,   
\end{align}
and further induces a coupling of momentum $\eone{}$ to the shear sector. Denoting the induced shear perturbation as $\pi(p)=p \Ybar_{2}^{0}(\cos(\theta))/\sqrt{\langle p | p \rangle}$, one finds
\begin{align}
\langle \pi | \hat{K} | \eone \rangle  = 2k/\sqrt{15}\;, \qquad   \langle \eone | \hat{K} | \pi \rangle  = 2k/\sqrt{15}\;.
\end{align}
which allows for the following representation
\begin{align}
    i\hat{K}
    =&\frac{ik}{\sqrt{3}} \Big(|\ezero \rangle \langle  \eone | + |\eone \rangle \langle  \ezero | \Big)
    + \frac{2ik}{\sqrt{15}} \Big(|\eone \rangle \langle  \pi | + |\pi \rangle \langle  \eone | \Big)
    \nonumber \\
    &+ P_{Q} i\hat{K} P_{Q}
\end{align}
where $P_{Q}=1-|\ezero\rangle \langle \ezero| - |\eone\rangle \langle \eone|$ denotes the projection on the orthogonal sub-space of non-conserved quantities. Expanding a general perturbation $|\chi \rangle = \delta e |\ezero\rangle + \delta g |\eone \rangle + | \chi_{Q}\rangle$, one finds 
\begin{align}
\label{eq:egSimpleCoupling}
    \partial_{t} \delta e= -\frac{ik}{\sqrt{3}} \delta g\;, \qquad \partial_{t} \delta g= -\frac{ik}{\sqrt{3}} \delta e - \frac{2ik}{\sqrt{15}} \langle \pi | \chi_Q \rangle
\end{align}
while the evolution equation for $| \chi_{Q}\rangle = P_{Q} |\chi\rangle $ can be obtained by projecting Eq.~\eqref{eq:evolution}, yielding 
\begin{align}
\label{eq:chiQCoupling}
\big(\partial_t + P_{Q} (\mathcal{L}+i \hat{K}) P_{Q}\big) |\chi_{Q}\rangle = -\frac{2i k}{\sqrt{15}}~\delta g~|\pi \rangle 
\end{align}
Solving Eqs.~(\ref{eq:egSimpleCoupling},\ref{eq:chiQCoupling}) by means of a Laplace transform, $\delta e(\omega)=\int_{0}^{\infty}dt~ e^{i\omega t} \delta e(t)$, one obtains
\begin{align}
    -i\omega \begin{pmatrix}
        \delta e \\ \delta g
    \end{pmatrix} = \begin{pmatrix}
        0 & -ik/\sqrt{3} \\
        -ik/\sqrt{3} & -\Sigma(\omega,k)
    \end{pmatrix} 
    \begin{pmatrix}
        \delta e \\ \delta g
    \end{pmatrix} + \begin{pmatrix}
        \delta e_{0} \\ \delta g_{0}
    \end{pmatrix}
\end{align}
where $\delta e_{0},\delta g_{0}$ denote the initial energy/momentum perturbations, and the self-energy $\Sigma(\omega,k)$ is obtained by formally solving  Eq.~(\ref{eq:chiQCoupling})
\begin{align}
\label{eq:SelfEnergy}
    \Sigma(\omega,k)= \frac{4 k^2}{15} \langle \pi | \Big(-i\omega + P_{Q} (\mathcal{L} +i \hat{K} ) P_{Q} \Big)^{-1}|\pi \rangle 
\end{align}
assuming that only the conserved quantities $\delta e_0$ and $\delta g_0$ are initially excited. Specifically, for the energy response $\delta e$ to an initial energy perturbation $\delta e_0$, one then obtains the (retarded) Green's function
\begin{align}
\label{eq:GeeGeneral}
    G_{ee}^{R}(\omega,k)=\frac{i\omega - \Sigma(\omega,k)}{\omega^2 +i \omega \Sigma(\omega,k) - \frac{k^2}{3}}\;,
\end{align}
whose singularities in the complex frequency plane yield the spectrum of hydrodynamic and non-hydrodynamic excitations of the theory.
Since $\mathcal{L}$ is real and parity invariant, while $i\hat{K}$ changes sign both under complex conjugation and under parity, $\mathcal{L}+i\hat{K}$ is invariant under their combination.
Hence, its eigenvalues are either real or come in complex conjugate pairs, i.e.~the frequencies $\omega$ are either purely imaginary or come in pairs with equal $\mathrm{Im}\,\omega$ and opposite $\mathrm{Re}\,\omega$.

\paragraph{Sound modes \& transport coefficients.}---%
For small $k$, the expansion of the self-energy naturally links these excitations to the spectrum of the linearized collision operator discussed before.
By virtue of Eq.~(\ref{eq:SelfEnergy}) and the spectral representation in Eq.~(\ref{eq:Lspectral}), the lowest non-trivial order of the expansion takes the form
\begin{align}
    \Sigma(\omega,k)
    = \frac{4k^2}{15} \SumInt_{n} \frac{Z_{2,n}}{-i\omega + \Omega_{2,n}} +\mathcal{O}(k^4)
\end{align}
where $\Omega_{2,n}$ are the eigenvalues of the linearized collision operator in the $\ell=2$ channel and $Z_{2,n}=|\langle \pi | \chi_{2,n} \rangle|^2$, with $\SumInt_n Z_{2,n}=\langle\pi|\pi\rangle=1$, denotes the overlap of the associated eigenmodes $| \chi_{2,n} \rangle$  with the induced shear stress $|\pi \rangle$.

Since for $k>0$ the zero modes associated with the conserved energy and momentum density turn into sound modes, their dispersion relation at small $k$ can be obtained 
by further expanding $\Sigma(\omega,k)\simeq\frac{4k^2}{15} (S^{(2)}_{0} +i \omega S^{(2)}_{1})$ for small frequencies $\omega$, with $S^{(2)}_{m}=\SumInt_n Z_{2,n}/{(\Omega_{2,n})}^{m+1}$.
Inserting into Eq.~(\ref{eq:GeeGeneral}), one then finds
\begin{align}
    G_{ee}^{\rm sound}(\omega,k) \simeq \sum_{\pm} \frac{iZ_{\pm}}{\omega-\omega_{\pm}}
\end{align}
where
\begin{align}
    \omega_{\pm}
     &=\pm\frac{k}{\sqrt3}\big[1+\frac{2k^2}{3}\frac{\eta}{sT}\big(\tau_\pi-\frac{\eta}{sT}\big)\big]-i\frac{2k^2}{3}\frac{\eta}{sT}+\mathcal O(k^4)\;,\nonumber\\
    Z_{\pm}
     & =\frac12\pm\frac{ik}{\sqrt3}\frac{\eta}{sT}+\mathcal O(k^2)\;,
    \label{eq:soundpoles}
\end{align}
with the transport coefficients
\begin{align}
    \frac{\eta}{sT}
     & =\frac15\SumInt_n\frac{Z_{2,n}}{\Omega_{2,n}} \;,\quad
    \frac{\eta\tau_\pi}{sT}
     =\frac15\SumInt_n\frac{Z_{2,n}}{\Omega_{2,n}^2} \;.
    \label{eq:eta_taupi}
\end{align}

\begin{figure}[t]
    \centering
    \includegraphics{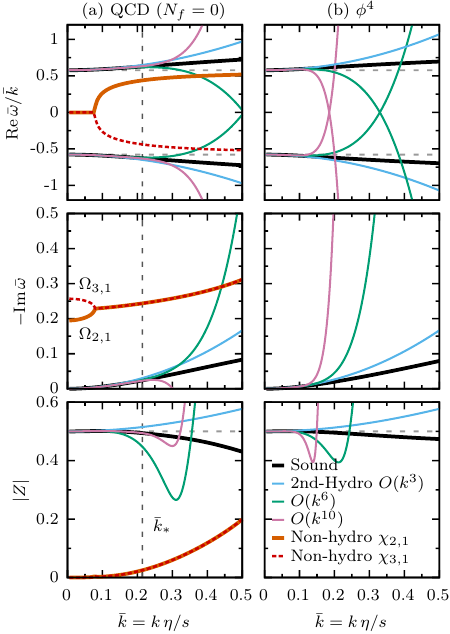}
    \caption{Dispersion relation $\bar\omega(k)=\omega\,\eta/s$ and residues $|Z(k)|$, of sound modes (black) and non-hydrodynamic modes $\chi_{2,1}$ (orange) and $\chi_{3,1}$ (red dashed), as a function of wave-number $\bar k=k\,\eta/s$ for pure glue QCD (left) and scalar $\phi^4$ theory (right). Different colored curves show comparison to $3^{rd},6^{th}$ and $10^{th}$ order of gradient expansion for sound modes (see Supplemental Material, Eq.~\eqref{eq:orders}), with the vertical dashed line indicating the estimated finite radius of convergence for pure glue QCD.}
    \label{fig:soundseries}
\end{figure}

We show the dispersion relation for sound modes in Fig.~\ref{fig:soundseries}, where the top rows show the real and imaginary parts of $\omega(k)$ and the bottom panel gives the residue $|Z_{\pm}|$ for pure glue QCD (left) and scalar $\phi^4$ theory (right).
Solid black curves in each panel of Fig.~\ref{fig:soundseries} correspond to the numerical solution of the full eigenvalue problem, which is compared to different orders of the gradient expansion (see Supplemental Material).
Since the operator $\|\hat K\|=k$ is bounded, analytic perturbation theory~\cite{Kato:1995} guarantees convergence of the series for $k<\min_\ell\Omega_{\ell,1}/2$, i.e. half the spectral gap between the zero modes and the rest of the spectrum~\cite{Gavassino:2026btp}. Specifically, for pure glue QCD the lowest non-zero eigenvalue is $\Omega_{2,1}$, so the series converges at least up to $\bar k=\bar\Omega_{2,1}/2\simeq0.10$ (Fig.~\ref{fig:soundseries}), and in practice we obtain $\bar{k}\simeq 0.21$ as an estimate for the radius of convergence from the root test $|a_n|^{-1/n}$ of the coefficients of $\omega_{\pm}(k)=\sum_n a_nk^n$ (see Supplemental Material).
Conversely, for scalar $\phi^4$ theory there is no spectral gap and the gradient expansion is expected to diverge for any $k>0$, such that including higher orders in $k$ only deteriorates the description of the dispersion relation in Fig.~\ref{fig:soundseries}. Nevertheless, in both cases the sound pole persists and evolves smoothly beyond the radius of convergence of the gradient expansion~\cite{Heller:2015dha,Gavassino:2024pgl,Ochsenfeld:2023wxz} and its all order dispersion relation can be well described by a Pad\'e approximant (see Supplemental Material).

\paragraph{Hydrodynamic transport coefficients.}---%
\begin{figure}[th]
    \centering
    \includegraphics{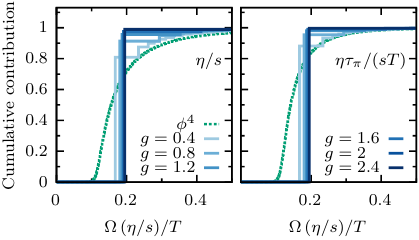}
    \caption{Cumulative contribution of individual modes to the shear viscosity $\eta/s$ (left) and relaxation time $\eta \tau_\pi / (sT)$ (right) according to Eq.~\eqref{eq:eta_taupi} for pure glue QCD at different coupling strength $g=0.4-2.4$ and scalar $\phi^4$ theory (dashed). Isolated modes provide the dominant contribution to the shear viscosity of QCD, which for large couplings approaches the limit of a single relaxation rate $T/(5\,\eta/s)$, shown by a vertical dashed line.}
    \label{fig:shearg}
\end{figure}
Based on Eq.~\eqref{eq:eta_taupi} we can also study the contribution of isolated modes to the shear viscosity $\eta/s$ and its relaxation time $\tau_{\pi}$, as depicted in Fig.~\ref{fig:shearg} where we present the cumulative sum of Eq.~\eqref{eq:eta_taupi}, as a function of $\Omega/(T\eta/s)$, so that each step represents the relative contribution of $\eta/s$ and $\eta \tau_\pi / (sT)$ by an individual mode.
We find that for pure glue QCD, the lowest isolated mode $\chi_{2,1}$ has by far the largest contribution to the transport coefficients at every value of the coupling constant $g=0.4-2.4$, and its contribution increases with increasing coupling constant.
While our results for $\eta/s$ and $T\tau_{\pi}$ obtained from Eq.~\eqref{eq:eta_taupi} are in excellent agreement with prior determinations in~\cite{Arnold:2003zc} and~\cite{York:2008rr} (see Supplemental Material), we find it remarkable that at large coupling, pure glue QCD approaches the behavior of a theory with a single relaxation time $\tau_R=1/\Omega_{2,1}$, where $\eta/s=\tau_RT/5$ and $\tau_\pi=\tau_R$ saturates the bound $\tau_{\pi}/(\eta/sT)\geq 5$~\cite{Ghiglieri:2018dgf}.
In contrast, for scalar $\phi^4$ theory the viscosity $\eta/s \simeq 6.94\times10^{3}/\lambda^2$ builds up continuously from the continuum resulting in $\tau_{\pi}/(\eta/sT) \simeq 6.11$~\cite{York:2008rr}, as in ~\cite{Rocha:2024cge}, where a similar analysis for $\phi^4$ theory has been carried out using Boltzmann statistics, for which the spectrum is known analytically~\cite{Denicol:2022bsq}.

\paragraph{Non-hydrodynamic modes.}---%
Next, in order to investigate non-hydrodynamic excitations, the full frequency ($\omega$) dependence of the self-energy is required.
However, since we are particularly interested in the low-lying non-hydrodynamic excitations, i.e. the modes which relax most slowly, it is sufficient to keep only the contribution from modes with the smallest eigenvalues of the linearized collision operator, which for pure glue QCD are the first modes in the $\ell=2,3$ channels.
By limiting the projection in Eq.~(\ref{eq:SelfEnergy}) to the sub-space $Q'$ spanned by the modes $|\chi_{2,1}\rangle,|\chi_{3,1}\rangle$, the projected evolution operator can be represented as a $2\times2$ matrix
\begin{align}
    (-i\omega +  P_{Q'}(\mathcal{L} +i \hat{K})P_{Q'})=\begin{pmatrix}
        -i\omega+\Omega_{2,1} & ik \gamma \\
        ik \gamma & -i\omega +\Omega_{3,1}
    \end{pmatrix}
\end{align}
where $ik\gamma=\langle\chi_{2,1}| i\hat{K} |\chi_{3,1}\rangle = ik \langle\chi_{2,1}| \cos(\theta) |\chi_{3,1}\rangle$ and the self-energy is given by
\begin{align}
 \Sigma(\omega,k)=\frac{4k^2}{15} Z_{2,1}   \frac{-i\omega +\Omega_{3,1}}{(-i\omega +\Omega_{3,1})(-i\omega +\Omega_{2,1})+\gamma^2k^2}
\end{align}
Within this truncation, the sound propagator in Eq.~(\ref{eq:GeeGeneral})  exhibits the following partial fraction decomposition
\begin{align}
    G(\omega,k)=\sum_{\pm} \frac{iZ_{\pm}}{\omega-\omega_{\pm}} +  \sum_{q} \frac{i Z_{q}^{NH}}{\omega-\omega^{NH}_{q}}
\end{align}
and thus features four isolated singularities, which correspond to 
the sound modes in Eq.~\eqref{eq:soundpoles},\footnote{Note that within this truncation the transport coefficients in Eqs.~\eqref{eq:eta_taupi} only receive the contribution from the first mode, i.e. $\eta/(sT)=Z_{2,1}/(5\Omega_{2,1})$, $\tau_\pi=1/\Omega_{2,1}$.} as well as two non-hydrodynamic modes.
By virtue of
\begin{align}
    \omega^{NH}_{2}
    =& -i \Omega_{2,1}  -ik^2 \Big[ \frac{\gamma^2}{\Omega_{3,1}-\Omega_{2,1}}- \frac{4}{3} \frac{\eta}{sT}\Big]+\mathcal{O}(k^4) \\
    \omega^{NH}_{3}
    =& -i \Omega_{3,1}  +ik^2 \frac{\gamma^2}{\Omega_{3,1}-\Omega_{2,1}} +\mathcal{O}(k^4)
\end{align}
these are analytically connected to the discrete spectrum of the linearized collision operator, and develop a finite contribution to the sound propagator, e.g.
\begin{align}
    Z^{NH}_{2}&=\frac{4 Z_{2,1}}{45\Omega_{2,1}^4} k^4 +\mathcal{O}(k^6)\;,
\end{align}
While for small $k$, the non-hydrodynamic modes remain purely imaginary, corresponding to an exponential decay of transient excitations, the mode coupling term in $\omega^{NH}_{2}$ dominates, such that the non-hydrodynamic modes approach each other, and merge for $k\geq k_c$ where they develop a finite real part, corresponding to damped oscillatory behavior. Strikingly, the features that emerge from this simple analysis can also be observed in Fig.~\ref{fig:soundseries}, where orange and red dashed lines show the two lowest non-hydrodynamic modes obtained from a full numerical diagonalization of the evolution operator including all modes up to $\ell_{\rm max}=15$.

\paragraph{Conclusions.}
We have investigated the spectrum of non-hydrodynamic excitations of leading order effective kinetic theory of pure glue QCD, and demonstrated that -- in sharp contrast to scalar $\phi^4$ theory -- the linearized collision operator exhibits a spectral gap.
Since in QCD a hard parton exchanges energy with the medium at a rate that is independent of its energy, the continuum of the spectrum starts at a finite threshold $\Omega_c$, below which the spectrum features a discrete set of isolated non-hydrodynamic modes.
By analyzing the kinetic response at finite wave-number $k\neq0$, we showed that the lowest isolated shear mode provides the dominant contribution to the transport coefficients $\eta$ and $\tau_\pi$, such that second-order hydrodynamics is controlled, to good accuracy, by a single microscopic relaxation rate.
Beyond the transport coefficients, the gap guarantees a finite radius of convergence of the gradient expansion of the sound modes, while the transient dynamics is described by a small number of isolated non-hydrodynamic modes, the lowest of which merge into a damped oscillation at finite wave-number.

Evidently, this letter opens several new and interesting directions, e.g. it would be interesting to extend the present analysis to full QCD kinetic theory with dynamical quarks, to further analyze the spectrum of non-hydrodynamic modes, and to study their excitation over the course of a non-equilibrium evolution~\cite{Brewer:2019oha,Brewer:2022vkq,Rajagopal:2024lou}, and we intend to return to all of these aspects in forthcoming publications.

\paragraph{Acknowledgments.}---%
We thank Victor~E.~Ambrus, Lorenzo Gavassino, Aleksas Mazeliauskas, Guy D. Moore and Stephan Ochsenfeld for valuable discussions. We acknowledge the use of generative AI (Claude, Opus 5.5) for assistance in software development, data analysis and literature search.  This work is supported by the Deutsche Forschungsgemeinschaft (DFG) under grant CRC-TR 211 “Strong-interaction matter under extreme conditions” project no. 315477589-TRR 211.

\bibliography{ref}

\ifsupplementseparate\else
    \clearpage
    \onecolumngrid
    \begin{center}
        \textbf{\large Supplemental Material}
    \end{center}
    \twocolumngrid
    \supplementnumbering

\input{supplementary.tex}

    \clearpage
\fi

\end{document}

%% file: prl_macros.tex
\usepackage{graphicx}%
\usepackage{bm}%
\usepackage{amsmath,amssymb,mathrsfs,amsfonts}
\usepackage{xfrac,color,xcolor}
\usepackage{xr-hyper}%
\usepackage{hyperref}%

\newcommand{\SumInt}{\mathop{\mathchoice
    {\ooalign{$\displaystyle\sum$\cr\hidewidth$\displaystyle\int$\hidewidth\cr}}
    {\ooalign{$\textstyle\sum$\cr\hidewidth$\textstyle\int$\hidewidth\cr}}
    {\ooalign{$\scriptstyle\sum$\cr\hidewidth$\scriptstyle\int$\hidewidth\cr}}
    {\ooalign{$\scriptscriptstyle\sum$\cr\hidewidth$\scriptscriptstyle\int$\hidewidth\cr}}}\limits}
\newcommand{\Ybar}{\bar{Y}}  %
\newcommand{\ezero}{\mathfrak{e}}   %
\newcommand{\eone}{\mathfrak{g}}    %

\definecolor{airforceblue}{rgb}{0.0, 0.18, 0.39}
\definecolor{ballblue}{rgb}{0.13, 0.67, 0.8}

\newcommand{\supplementnumbering}{%
    \setcounter{secnumdepth}{3}%
    \setcounter{equation}{0}\setcounter{figure}{0}\setcounter{table}{0}\setcounter{section}{0}%
    \renewcommand{\theequation}{S\arabic{equation}}%
    \renewcommand{\thefigure}{S\arabic{figure}}%
    \renewcommand{\thetable}{S\arabic{table}}%
    \renewcommand{\thesection}{S\Roman{section}}%
}

%% file: supplementary.tex
\section{Discretization and eigenfunctions of the linearized collision operator}
\label{sec:supp1}
We compute the spectrum of $\mathcal L$ at $k=0$ with the full leading-order matrix elements and collinear splitting rates of Ref.~\cite{Arnold:2003zc}.
As in Refs.~\cite{Ochsenfeld:2023wxz,Ochsenfeld:2024rxq}, the perturbation is expanded in piecewise-linear functions of the momentum, here combined with Legendre polynomials in the angle,
\begin{align}
    \chi(p,\cos\theta)
    =\sum_{i,\ell}c_{i\ell}\,h_i(p)\,P_\ell(\cos\theta) \;,
\end{align}
where $h_i(p)$ equals one at the grid point $p_i$ and falls linearly to zero at the neighboring points of a uniform grid with spacing $\Delta p\simeq T/8$ up to a maximal momentum $p_{\max}$.
Since $\mathcal L$ does not mix different $\ell$, in this basis each $\ell$ has its own finite set of levels $\Omega_{\ell,n}$ with eigenfunctions $\chi_{\ell,n}$.
They follow from the generalized eigenvalue problem
\begin{align}
    \sum_{i'}\langle h_iP_\ell|\mathcal L|h_{i'}P_\ell\rangle\,c_{i'\ell}=\Omega_{\ell,n}\sum_{i'}\langle h_iP_\ell|h_{i'}P_\ell\rangle\,c_{i'\ell}\;.
\end{align}
The momentum discretization is not orthogonal, since the functions $h_i$ of neighboring grid points overlap, so the matrix of the inner product on the right-hand side is not the identity and the eigenvalue problem is a generalized one.

\begin{figure}[th]
    \centering
    \includegraphics{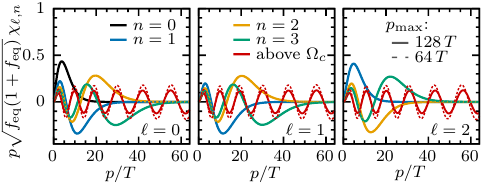}
    \caption{Eigenfunctions $\chi_{\ell,n}$ of the linearized collision operator of pure glue QCD for $\ell=0,1,2$ (left to right), normalized to $\langle\chi_{\ell,n}|\chi_{\ell,n}\rangle=1$ and multiplied by $p\sqrt{f_{\rm eq}(1+f_{\rm eq})}$, such that their square gives the distribution of the norm in $p$.
    Different curves show the zero mode $\chi_{0,0}$ (black), the lowest isolated modes $\chi_{\ell,1-3}$ and the first level above $\Omega_c$, for $p_{\max}=128\,T$ (solid) and $64\,T$ (dashed).
    Isolated modes are localized at momentum of order $10T$, whereas the level above $\Omega_c$ extends up to the cutoff.}
    \label{fig:eigfun}
\end{figure}
In order to illustrate the distinction between isolated modes and the continuum, we show the corresponding eigenfunctions for pure glue QCD in Fig.~\ref{fig:eigfun}.
The lowest nonzero $\ell=0$ modes are concentrated at momenta of order $10T$ and decay well before the cutoff, so that they do not change when $p_{\max}$ is doubled.
The first level above $\Omega_c$ is instead a standing wave that oscillates up to the cutoff, as expected for a state of the continuum, which is carried by arbitrarily hard partons.

\section{Shear viscosity and shear relaxation time}
\begin{figure}[th]
    \centering
    \includegraphics{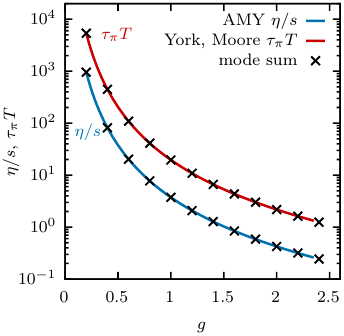}
    \caption{Shear viscosity $\eta/s$ and shear relaxation time $\tau_\pi T$ of pure glue QCD as a function of the coupling strength $g$.
        Mode sums according to Eq.~\eqref{eq:eta_taupi} (crosses) are compared to the results of AMY~\cite{Arnold:2003zc} for $\eta/s$ and York and Moore~\cite{York:2008rr} for $\tau_\pi T$ (lines).}
    \label{fig:amy}
\end{figure}

Based on Eq.~\eqref{eq:eta_taupi} we can determine the shear viscosity and the shear relaxation time of pure glue QCD directly from the $\ell=2$ spectrum.
Figure~\ref{fig:amy} compares them with the shear viscosity of AMY~\cite{Arnold:2003zc} and the shear relaxation time of York and Moore~\cite{York:2008rr}. Excellent agreement is observed and we conclude that the mode sum in Eq.~\eqref{eq:eta_taupi} reproduces both results over the whole range of couplings.
The values we extract are listed in Table~\ref{tab:etas}.
\begin{table}[th]
    \label{tab:etas}
    \centering
    \begin{tabular}{ccc}
        \hline\hline
        $g$ & $\eta/s$ & $\tau_\pi T$ \\
        \hline
        0.4 & 81.6 & 447 \\
        0.8 & 7.75 & 41.1 \\
        1.2 & 2.08 & 10.9 \\
        1.6 & 0.844 & 4.35 \\
        2.0 & 0.425 & 2.18 \\
        2.4 & 0.244 & 1.24 \\
        \hline\hline
    \end{tabular}
    \caption{Shear viscosity and shear relaxation time of pure glue QCD from the mode sums in Eq.~\eqref{eq:eta_taupi} for the couplings shown in Fig.~\ref{fig:shearg}.}
\end{table}

\section{Sound and non-hydrodynamic modes at finite $k$}
\label{app:CF}
\paragraph{Numerical determination of dispersion relations.}---%
When considering finite $k$ we expand the perturbation in the eigenfunctions $\chi_{\ell,n}$ with $\ell\le15$, in which $\mathcal L$ is diagonal and $\hat K$ couples $\ell$ to $\ell\pm1$ through the recurrence relation for $\cos\theta$.
The resulting matrix $\mathcal L+i\hat K$ is diagonalized numerically for each $\bar k$, and both the sound modes and the non-hydrodynamic modes $\chi_{2,1}$ and $\chi_{3,1}$ of Fig.~\ref{fig:soundseries} are followed by increasing $\bar k$ in small steps.
Starting from $\omega=\pm k/\sqrt3$ for the sound modes and from $\omega=-i\Omega_{2,1}$, $-i\Omega_{3,1}$ for the non-hydrodynamic modes, at each step we select the eigenvalue closest to the linear extrapolation from the two previous steps.
Since $\mathcal L+i\hat K$ is complex symmetric, the residue of a pole with eigenvector $\chi_{\ell,n}$ in the energy response follows as $Z= \langle\ezero|\chi_{\ell,n}\rangle^2/\langle\chi_{\ell,n}|\chi_{\ell,n}\rangle$.
We have checked that the results are numerically stable with respect to the momentum cutoff, the number of $\ell$ sectors and the step size in $k$.

\paragraph{Continued fraction representation of the self-energy.}---%
In order to obtain the gradient expansion to high orders, we derive a continued-fraction representation of the self-energy~\eqref{eq:SelfEnergy}, and use it to compute the small-$k$ series of the sound poles to high order.
Starting point is the evolution of the non-conserved part~\eqref{eq:chiQCoupling}, which for an initial perturbation of the conserved quantities only, $|\chi_Q(t=0)\rangle=0$, becomes after Laplace transform
\begin{align}
    P_Q(\mathcal L+i\hat K-i\omega)P_Q\,|\chi_Q(\omega)\rangle=-\frac{2ik}{\sqrt{15}}\,\delta g(\omega)\,|\pi\rangle\;.
\end{align}
The momentum perturbation $\delta g$ therefore acts as a source for the shear perturbation $|\pi\rangle$, with $\pi=p\,\Ybar_2^0/\sqrt{\langle p|p\rangle}$ and $\langle\pi|\pi\rangle=1$, and the response of the non-conserved modes is $|\chi_Q(\omega)\rangle=-\frac{2ik}{\sqrt{15}}\,\delta g(\omega)\,R(\omega,k)|\pi\rangle$, with the resolvent 
\begin{align}
    R(\omega,k)=\big[P_Q(\mathcal L+i\hat K-i\omega)P_Q\big]^{-1}\;,
    \label{eq:Resolvent}
\end{align}
on the non-conserved modes.
Inserting $|\chi_Q(\omega)\rangle$ back into the evolution of $\delta g$ in Eq.~\eqref{eq:egSimpleCoupling} yields the self-energy $\Sigma(\omega,k)=\tfrac{4k^2}{15}\langle\pi|R(\omega,k)|\pi\rangle$, such that the problem reduces to computing $R(\omega,k)|\pi\rangle$.
Which by virtue of Eq.~\eqref{eq:Resolvent}, satisfies
\begin{align}
    P_Q(\mathcal L+i\hat K-i\omega)P_Q\,R(\omega,k)|\pi\rangle=|\pi\rangle\;.
\end{align}
We expand $R|\pi\rangle$ in terms of the contributions from different $l$ sectors, $(R|\pi\rangle)_\ell$, where $\mathcal L$ is diagonal in each sector, $(\mathcal L_\ell)_{nm}=\Omega_{\ell,n}\delta_{nm}$, and streaming connects neighboring sectors through the matrices
\begin{align}
    (C_{\ell\ell'})_{nm}=\langle \chi_{\ell,n}|\cos\theta|\chi_{\ell',m}\rangle \ , \qquad\text{for}\quad \ell'=\ell\pm1 \ ,
    \label{eq:Cll}
\end{align}
where $C_{\ell'\ell}=C_{\ell\ell'}^T$ as $\cos\theta$ is symmetric in the scalar product.
The $\ell$ components of the evolution equation of $R(\omega,k) | \pi \rangle$ then form a chain,
\begin{align}
    (\mathcal L_\ell-i\omega)(R|\pi\rangle)_\ell
    +ik\,C_{\ell,\ell-1}(R|\pi\rangle)_{\ell-1}
    \nonumber\\
    +ik\,C_{\ell,\ell+1}(R|\pi\rangle)_{\ell+1}=\delta_{\ell2}\,|\pi\rangle \ ,
    \label{eq:chain}
\end{align}
where only the $\ell=2$ equation has a source and the chain ends at $\ell=0$.

The chain is solved by eliminating the sectors one at a time.
The $\ell=0$ equation gives
\begin{align}
    (R|\pi\rangle)_0
    =-ik(\mathcal L_0-i\omega)^{-1}C_{01}(R|\pi\rangle)_1\;,
\end{align}
and inserting this into the $\ell=1$ equation gives
\begin{align}
    (R|\pi\rangle)_1
    =-ik\,R_1C_{12}(R|\pi\rangle)_2\;,
\end{align}
where we defined the dressed resolvent of the $\ell=1$ sector,
\begin{align}
    R_1(\omega)
    =\big[\mathcal L_1-i\omega+k^2\,C_{10}(\mathcal L_0-i\omega)^{-1}C_{01}\big]^{-1}\;.
\end{align}
Above $\ell=2$ the same elimination proceeds downwards in $\ell$, and the recursion relation for the dressed resolvents is
\begin{align}
    R_\ell(\omega)
    \overset{\ell>2}{=}
    \left[ (\mathcal L_\ell-i\omega)
    +k^2\,C_{\ell,\ell+1}R_{\ell+1}(\omega)C_{\ell+1,\ell}
    \right]^{-1}\;.
\end{align}
Inserting $(R|\pi\rangle)_1$ and $(R|\pi\rangle)_3$ into the $\ell=2$ equation, and using $\langle \pi|R|\pi\rangle=\langle \pi|(R|\pi\rangle)_2$, the self-energy becomes a matrix continued fraction,
\begin{align}
    \Sigma(\omega,k)
    = & \frac{4k^2}{15}\Big\langle\pi\Big|\big[\mathcal L_2-i\omega+k^2C_{21}R_1C_{12}\nonumber\\
      & \qquad +k^2C_{23}R_3C_{32}\big]^{-1}\Big|\pi\Big\rangle \ .
\end{align}
Each $R_\ell$ is the resolvent of the sector $\ell$ dressed by streaming into the higher sectors, and $k^2C_{\ell,\ell+1}R_{\ell+1}C_{\ell+1,\ell}$ is its self-energy, with the same structure as $\Sigma$.
Setting $R_\ell=(\mathcal L_\ell-i\omega)^{-1}$ inside the bracket and expanding to first order in $k^2$ gives the $k^4$ term of the self-energy, which contains the sectors $\ell=1$ and $3$.

\paragraph{Gradient expansion \& recursion relations for high-order coefficients.}---%
The sound poles follow from the eigenvalue condition order by order in $k$.
The self-energy depends on $k$ only through $k^2$, vanishes at $k=0$ and is regular at $\omega=0$.
We insert $\omega=\sum_ia_ik^i$ into the eigenvalue condition $\omega^2+i\omega\,\Sigma(\omega,k)=k^2/3$, the zeros of the denominator of Eq.~\eqref{eq:GeeGeneral}, and solve order by order, expanding $\Sigma$ around $\omega=0$ and $k=0$.
At order $k^0$ the self-energy does not contribute, $a_0^2=0$, and at order $k^1$ the equation $2a_0a_1=0$ is satisfied identically.
Since $\omega=\mathcal O(k)$ and $\Sigma(\omega,k)=\mathcal O(k^2)$, the term $i\omega\Sigma(\omega,k)$ starts at order $k^3$, and the first orders are
\begin{align}
    k^2: & \quad a_1^2-\frac13=0 \ ,\nonumber\\
    k^3: & \quad 2a_1a_2=-i\,a_1\,\frac{\partial\Sigma(\omega,k)}{\partial k^2}\bigg|_{\omega=k=0} \ ,\nonumber\\
    k^4: & \quad 2a_1a_3+a_2^2=-i\,a_2\,\frac{\partial\Sigma(\omega,k)}{\partial k^2}\bigg|_{\omega=k=0}
    \nonumber\\
         & \qquad\qquad\qquad\qquad -i\,a_1^2\,\frac{\partial^{2}\Sigma(\omega,k)}{\partial\omega\,\partial k^2}\bigg|_{\omega=k=0} \ ,\nonumber\\
    k^n: & \quad \sum_{j=1}^{n-1}a_ja_{n-j}
    =-i\sum_{b\ge1}\ \sum_{a\ge0}\frac{1}{a!\,b!}\,\frac{\partial^{a+b}\Sigma(\omega,k)}{\partial\omega^a\,\partial(k^2)^b}\bigg|_{\omega=k=0}\nonumber\\
         & \qquad\times\sum_{i_0+\dots+i_a=n-2b}a_{i_0}\cdots a_{i_a} \ ,
    \label{eq:orders}
\end{align}
for $n\ge3$, where the indices $i_0,\dots,i_a\ge1$ since $a_0=0$.
The term $b$ comes from the dependence of $\Sigma(\omega,k)$ on $k^2$, and the term $a$ from its dependence on $\omega=\sum_ia_ik^i$, which contributes the product of $a+1$ coefficients together with the explicit factor $\omega$ in $i\omega\Sigma(\omega,k)$.
At each order $k^{j+1}$ the unknown $a_j$ enters only through $2a_1a_j$, so every order is a linear equation for the next coefficient.
Since the $k^2$ term of the self-energy is $\tfrac{4k^2}{15}\langle\pi|(\mathcal L-i\omega)^{-1}|\pi\rangle$ on the non-conserved modes, its derivatives with respect to $\omega$ are the moments $S^{(2)}_m=\langle\pi|\mathcal L^{-(m+1)}|\pi\rangle=\SumInt_nZ_{2,n}/\Omega_{2,n}^{m+1}$,
\begin{align}
    \frac{\partial^{j+1}\Sigma(\omega,k)}{\partial\omega^j\,\partial k^2}\bigg|_{\omega=k=0}=\frac{4}{15}\,i^j\,j!\,S^{(2)}_{j} \ ,
\end{align}
and the solution of the first orders is
\begin{align}
    a_1 & =\pm\frac{1}{\sqrt3} \ , \qquad
    a_2=-\frac{2i}{15}S^{(2)}_0 \ ,\nonumber\\
    a_3 & =\pm\frac{2}{15\sqrt3}\Big(S^{(2)}_1-\frac{\big(S^{(2)}_0\big)^2}{5}\Big) \ ,
\end{align}
which reproduces Eq.~\eqref{eq:soundpoles} at $\mathcal{O}(k^3)$.
Higher orders follow from the same recursion, with the derivatives of $\Sigma(\omega,k)$ evaluated from the continued fraction.

\begin{figure}[th]
    \centering
    \includegraphics{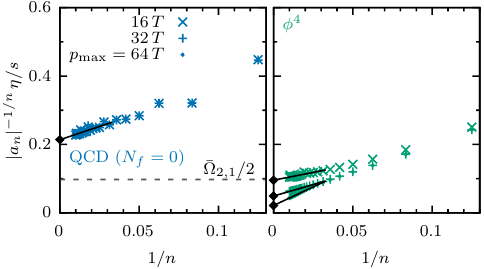}
    \caption{Root test $|a_n|^{-1/n}\,\eta/s$ of the coefficients of the gradient expansion of the sound modes as a function of $1/n$, for pure glue QCD (left) and scalar $\phi^4$ theory (right).
    Different curves show $p_{\max}=64\,T$ (dots), $32\,T$ (pluses) and $16\,T$ (crosses), with black lines indicating linear extrapolations in $1/n$ to $n\to\infty$ (diamonds) and the horizontal dashed line indicating the guaranteed radius of convergence $\bar\Omega_{2,1}/2$.}
    \label{fig:radius}
\end{figure}
\paragraph{Estimated radius of convergence \& Pad\'e approximant.}---%
\begin{figure}[th]
    \centering
    \includegraphics{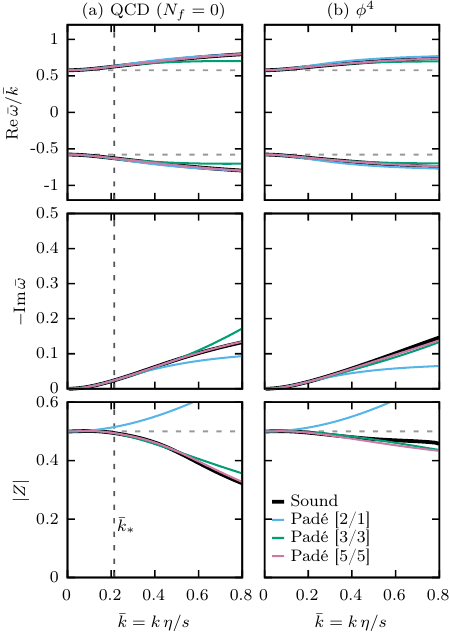}
    \caption{Dispersion relation $\bar\omega(k)$ and residue $|Z(k)|$ of sound modes (black) as in Fig.~\ref{fig:soundseries}, for pure glue QCD (left) and scalar $\phi^4$ theory (right).
        Different colored curves show the Pad\'e approximants $[2/1]$, $[3/3]$ and $[5/5]$ built from the coefficients of the gradient expansion at $\mathcal{O}(k^3)$, $\mathcal{O}(k^6)$ and $\mathcal{O}(k^{10})$, for both the dispersion relation and the residue, where the $[2/1]$ approximant of the residue reduces to the Taylor sum $Z=\tfrac12+i\bar k/\sqrt3$ since its $k^2$ coefficient vanishes, with the vertical dashed line indicating the estimated radius of convergence for pure glue QCD.}
    \label{fig:soundpade}
\end{figure}
\begin{table*}[th]
    \label{tab:pade}
    \centering
    \begin{tabular}{lllcccccc|ccccc}
        \hline\hline
        & & & $p_0$ & $p_1$ & $p_2$ & $p_3$ & $p_4$ & $p_5$ & $q_1$ & $q_2$ & $q_3$ & $q_4$ & $q_5$ \\
        \hline
        QCD & $\bar\omega_+$ & $[2/1]$ &  & $0.577$ & $-2.03i$ &  &  &  & $-2.37i$ &  &  &  &  \\
         & $\bar\omega_+$ & $[3/3]$ &  & $0.577$ & $-1.56i$ & $3.09$ &  &  & $-1.56i$ & $4.42$ & $1.24i$ &  &  \\
         & $\bar\omega_+$ & $[5/5]$ &  & $0.577$ & $-11.1i$ & $-73.2$ & $205i$ & $204$ & $-18.0i$ & $-109$ & $271i$ & $217$ & $1.68i$ \\
         & $Z_+$ & $[3/3]$ & $0.500$ & $-6.15i$ & $-19.7$ & $-1.54i$ &  &  & $-13.4i$ & $-54.9$ & $51.4i$ &  &  \\
         & $Z_+$ & $[5/5]$ & $0.500$ & $2.07i$ & $52.7$ & $-222i$ & $-262$ & $31.8i$ & $2.99i$ & $109$ & $-578i$ & $-1100$ & $870i$ \\
        \hline
        $\phi^4$ & $\bar\omega_+$ & $[2/1]$ &  & $0.577$ & $-2.37i$ &  &  &  & $-2.95i$ &  &  &  &  \\
         & $\bar\omega_+$ & $[3/3]$ &  & $0.577$ & $-7.59i$ & $-20.4$ &  &  & $-12.0i$ & $-25.0$ & $-5.22i$ &  &  \\
         & $\bar\omega_+$ & $[5/5]$ &  & $0.577$ & $-18.4i$ & $-197$ & $813i$ & $1050$ & $-30.7i$ & $-309$ & $1140i$ & $1140$ & $147i$ \\
         & $Z_+$ & $[3/3]$ & $0.500$ & $-1.26i$ & $50.1$ & $19.1i$ &  &  & $-3.67i$ & $96.0$ & $-83.3i$ &  &  \\
         & $Z_+$ & $[5/5]$ & $0.500$ & $-24.6i$ & $-357$ & $1460i$ & $-1250$ & $1560i$ & $-50.3i$ & $-772$ & $3800i$ & $1480$ & $4350i$ \\
        \hline\hline
    \end{tabular}
    \caption{Coefficients of the Pad\'e approximants~\eqref{eq:pade} of $\bar\omega_+$ and of the residue $Z_+$ in $\bar k$ shown in Fig.~\ref{fig:soundpade}, for pure glue QCD and scalar $\phi^4$ theory.
    The $[2/1]$ approximant of the residue reduces to the Taylor sum $\tfrac12+i\bar k/\sqrt3$.}
\end{table*}
The recursion~\eqref{eq:orders} gives the coefficients $a_n$ of the sound pole to high order, and the radius of convergence of the series follows from the root test, $\bar k_*=\lim_{n\to\infty}|a_n|^{-1/n}\,\eta/s$ (Fig.~\ref{fig:radius}).
For pure glue QCD the estimates are independent of the momentum cutoff and extrapolate linearly in $1/n$ to $\bar k_*\simeq0.21$, above the guaranteed radius $\bar\Omega_{2,1}/2\simeq0.10$.
Conversely, for scalar $\phi^4$ theory they decrease as the cutoff grows, so that the radius vanishes in the continuum limit $p_{\max}\to\infty$, as expected from a spectrum that reaches down to zero.

Beyond the radius of convergence the series of the sound pole can be resummed by a Pad\'e approximant built from the same coefficients,
\begin{align}
    \omega_{\pm}^{[L/M]}(k)
    = & \frac{\sum_{j=1}^{L}p_jk^j}{1+\sum_{j=1}^{M}q_jk^j}\;,
\end{align}
where the coefficients $q_j$ are determined by the linear system
\begin{align}
    \sum_{j=0}^{M}q_j\,a_{n-j}
    = & 0\quad(L<n\le L+M)\;,
    \label{eq:pade}
\end{align}
with $q_0=1$ and $p_n=\sum_{j=0}^{\min(n,M)}q_ja_{n-j}$, which agrees with the series at $\mathcal{O}(k^{L+M})$.
The $[5/5]$ Pad\'e approximant built from the sound-pole expansion at $\mathcal{O}(k^{10})$ reproduces the numerical dispersion relation over the range shown in Fig.~\ref{fig:soundpade}, while the $[5/5]$ approximant built from the residue expansion at the same order describes the residue magnitude, with the coefficients of all approximants listed in Table~\ref{tab:pade}.